\pdfoutput=1
\ifx\pdfcompresslevel\undefined\else
\fi
\documentclass[11pt,a4paper]{article}

\usepackage[utf8]{inputenc}
\usepackage[T1]{fontenc}
\usepackage{lmodern}
\usepackage[margin=1in]{geometry}
\usepackage{microtype}
\usepackage{graphicx}
\usepackage{amsmath,amssymb,amsfonts}
\usepackage{booktabs}
\usepackage[authoryear,round]{natbib}
\usepackage[hyphens]{url}
\usepackage[colorlinks=true,linkcolor=blue,citecolor=blue,urlcolor=blue]{hyperref}
\usepackage{comment}

\newcommand{\botrule}{\bottomrule}
\renewcommand{\abstract}[1]{%
  \begin{center}\textbf{Abstract}\end{center}
  \begin{quote}\small #1\end{quote}
}
\newcommand{\keywords}[1]{%
  \begin{quote}\small\noindent\textbf{Keywords:} #1\end{quote}
  \vspace{0.5em}
}
\providecommand{\doi}[1]{\href{https://doi.org/#1}{https://doi.org/#1}}

\title{\textbf{When Do Students Turn to GenAI? Help-Seeking, Independent Effort, and Learning Practices in Computing Education}}

\author{
  \textbf{Shajnin Haque Aishy}\thanks{Corresponding author: \href{mailto:shajnin.haque.aishy@g.bracu.ac.bd}{shajnin.haque.aishy@g.bracu.ac.bd}.}$^{\;\;1}$ \quad
  \textbf{Sajjad Ullah}$^{1}$ \quad
  \textbf{Ajwad Anwar}$^{1}$ \quad
  \textbf{Jannatun Noor}$^{2}$ \\[0.6em]
  \small $^{1}$Department of Computer Science and Engineering, BRAC University, Dhaka, Bangladesh\\
  \small $^{2}$Computing for Sustainability and Social Good (C2SG) Research Group,\\
  \small Department of Computer Science and Engineering, United International University, Dhaka, Bangladesh\\[0.4em]
  \small Emails: \texttt{\{shajnin.haque.aishy, sajjad.ullah, ajwad.anwar\}@g.bracu.ac.bd}, \texttt{jannatun@cse.uiu.ac.bd}
}

\date{}

\begin{document}

\maketitle

\abstract{Generative AI (GenAI) is increasingly used by computing students for academic support, raising concerns about independent problem-solving, peer learning, and institutional practices. This study examines how undergraduate computing students in Bangladesh integrate GenAI into their learning and how help-seeking patterns and academic conditions shape its use. We employed a sequential explanatory mixed-methods design, combining a survey across 11 public and private universities with follow-up interviews. Students who turned to GenAI as their first step on assignments reported lower confidence in working independently, greater perceived skill weakening, and more minimal-change copying than those who attempted tasks independently first. Interviews further revealed a shift from conceptual assistance during less demanding periods to shortcut-oriented use under clustered deadlines. Students also described changes in peer learning and mentoring, while unclear course policies and output-focused assessment shaped their use of GenAI. Although students valued GenAI as an accessible learning resource, they expressed support for more structured pedagogical integration. Drawing on these findings, we propose a conceptual, low-cost framework that aligns AI availability with learning and assessment contexts to support independent reasoning while retaining the educational benefits of GenAI.}

\keywords{Generative AI, Help Seeking, Learning Habits, Student Understanding, Higher Education, Cognitive Offloading, Computing Education}

\section{Introduction}
\label{sec:introduction}

When undergraduate computing students encounter compiler errors, unfamiliar algorithms, or programming assignments close to deadlines, conversational generative AI (GenAI) can provide explanations, debugging suggestions, and code within seconds. These tools offer accessible assistance beyond scheduled classes and office hours, potentially helping students overcome difficulties when instructional support is unavailable~\citep{3,denny2024,11}. However, this convenience raises an important question: when does AI assistance support understanding, and when does it replace the effort required to develop programming knowledge and independent problem-solving abilities? Programming proficiency involves more than producing functional code; it requires problem decomposition, tracing, debugging, and constructing mental models through sustained practice~\citep{20,21}. Thus, GenAI's educational implications depend not only on its capabilities but also on how students incorporate it into their learning practices.

Cognitive offloading---the delegation of cognitive tasks to external resources to reduce immediate mental effort---offers one perspective on this tension~\citep{risko2016cognitive}. In GenAI-assisted learning, students may offload tasks ranging from retrieving explanations and debugging suggestions to generating complete solutions. Although such assistance can make difficult tasks more manageable, relying on generated outputs without sufficient independent engagement may limit opportunities to practice reasoning and evaluate one's understanding. Research in computing education documents both benefits and risks: students use GenAI to understand concepts and solve programming problems, but studies also identify full-solution prompting, reduced exploration of alternative resources, and difficulties evaluating generated code~\citep{kazemitabaar2023,xue2024,prather2024,rahe2025}. These findings suggest that access and usage frequency alone cannot explain GenAI's relationship with learning. It is also important to examine when students seek AI assistance relative to their own attempts and how they regulate its use.

Help-seeking is also embedded in students' social and institutional learning environments. Students traditionally seek clarification from classmates, senior students, teaching assistants, and instructors through interactions involving questioning, explanation, and collaborative troubleshooting~\citep{58}. GenAI introduces another form of help-seeking, offering immediate, non-judgmental responses without requiring interaction with another person. Although research has examined preferences for AI-based assistance and its implications for traditional support channels~\citep{hou2024,denny2024}, less is known about how this shift relates to students' interactions with peers and mentors. Examining AI use alongside informal support networks and collaborative learning practices can help illuminate these changes.

Students' GenAI practices are further shaped by academic conditions. Assessment deadlines, competing coursework, limited feedback, and unclear expectations about acceptable AI use may influence whether students seek conceptual support or prioritize rapid task completion. Prior research has associated cognitive offloading and AI dependence with reduced critical-thinking engagement, emphasizing self-regulation and reflective use~\citep{gerlich2025,14,15}. Programming education studies likewise show that students' strategies range from seeking conceptual explanations to requesting complete solutions~\citep{kazemitabaar2023,rahe2025}. These practices are shaped by course structures: when assessment prioritizes final outputs over problem-solving processes, students may have fewer incentives to demonstrate their reasoning. Research has also highlighted challenges in developing institutional policies and adapting assessment to GenAI~\citep{34,49,24}.

These issues are particularly relevant in resource-constrained computing education contexts, where GenAI may serve both as a learning resource and as a response to gaps in instructional support. Research comparing computing students in Bangladesh and the United States has documented differences in AI affordability, access, and institutional guidance~\citep{28}. Studies of Bangladeshi higher education have also highlighted challenges involving digital access, connectivity, and instructional adaptation~\citep{43,44}. Such conditions complicate responses based on unrestricted adoption or blanket prohibition. Restricting access may remove an accessible source of assistance without addressing instructional limitations, while unguided use may encourage task completion over independent learning. Moreover, specialized AI learning platforms may require resources that some institutions cannot readily sustain~\citep{9,prottoy2025}.

Despite growing research on GenAI adoption, cognitive offloading, programming performance, AI-supported learning tools, and institutional policy, individual, social, and institutional dimensions are often examined separately. Further understanding is needed of how students' help-seeking unfolds during everyday coursework: how the timing of AI assistance relates to independent effort, how its use shifts under academic pressure, and how these practices intersect with human support networks and assessment expectations. Addressing this gap, we examine GenAI use among undergraduate computing students in Bangladesh, focusing on the relationship between help-seeking decisions, learning practices, and institutional conditions.

Specifically, we address the following research questions:

\begin{itemize}
    \item \textbf{RQ1:} How do undergraduate computing students in Bangladesh integrate generative AI into their everyday study and programming practices, and how does the timing of AI help-seeking in relation to independent effort relate to their learning habits?

    \item \textbf{RQ2:} How do students perceive generative AI as shaping their conceptual understanding, confidence in working without AI, critical engagement, and peer-to-peer learning practices under varying academic pressures?

    \item \textbf{RQ3:} What low-infrastructure course designs, assessment practices, and institutional policies do students consider useful for limiting unproductive cognitive offloading while preserving GenAI's learning-support benefits?
\end{itemize}

To investigate these questions, we use a sequential explanatory mixed-methods design, combining a survey of 80 CSE and SE students from 11 Bangladeshi universities with follow-up semi-structured interviews with 10 students.

Our findings show that help-seeking timing offers insights beyond usage frequency. Weekly GenAI use was not significantly associated with unassisted confidence or perceived skill weakening. However, students who turned to GenAI first reported lower confidence, greater perceived skill weakening, and more minimal-change copying than those who initially attempted tasks independently or consulted their notes. Interviews revealed a shift from conceptual support during less demanding periods to rapid task completion under deadline pressure. Students also described changes in peer study and mentoring, while unclear AI policies and output-focused assessment emerged as potential drivers of shortcut-oriented practices.

This study makes three contributions to Human--Computer Interaction (HCI), Computer-Supported Cooperative Work (CSCW), and computing education. First, it distinguishes the timing of AI help-seeking from usage frequency, offering a more situated account of cognitive offloading in everyday programming coursework. Second, it connects students' AI-first help-seeking with peer learning, mentoring, academic pressure, and institutional expectations, highlighting the social and structural conditions surrounding GenAI use. Third, it proposes a conceptual 2 $\times$ 2 framework combining pedagogical context (learning versus assessment) and AI availability (scaffolded versus restricted) to inform feasible, learning-oriented approaches to GenAI integration. This framework is a design proposal for future evaluation, not a tested intervention.

\section{Related Work}
\label{sec:related_work}

\subsection{Generative AI Adoption and Programming Practice in Computing Education}
\label{sec:rw_csed}

Foundational computing education research has long emphasized that programming proficiency depends on iterative mental-model formation, code tracing, debugging, and independent problem decomposition rather than passive reading of syntax~\citep{20}. Multi-institutional assessments demonstrated early on that without sustained unassisted coding practice, many students complete introductory courses unable to synthesize working solutions independently~\citep{21}. With the arrival of large language models (LLMs), tools such as Codex and conversational chatbots now perform at levels exceeding most human students even on intermediate Data Structures and Algorithms (DSA) examination tasks~\citep{11}, raising urgent questions about how students develop foundational fluency when executable code is available on demand.

Cross-institutional surveys report widespread GenAI use for conceptual clarification, brainstorming, drafting, and coding, alongside concerns about accuracy, academic integrity, and weakened independent reasoning~\citep{3,8,33,64}. Non-Western findings further challenge assumptions about usability: \citet{42} found that perceived ease of use negatively correlated with perceived learning value among Thai undergraduates, while non-native English users faced persistent barriers. In computing education, systematic reviews similarly report frequent use for debugging and code explanation, alongside concerns about reduced hands-on practice~\citep{17,52}.

Empirical studies show that learning outcomes depend on how students use GenAI, not merely on access. In an object-oriented programming course, \citet{71} found a negative correlation between chatbot use frequency and course grades, suggesting greater reliance among struggling learners. Prompting strategies also matter: whole-program prompts showed less favorable post-test trends than hybrid coding approaches~\citep{kazemitabaar2023}, while ChatGPT access reduced students' exploration of documentation and developer forums without improving learning gains~\citep{xue2024}. Behavioral studies further highlight novice vulnerabilities, including metacognitive difficulties and an \emph{illusion of competence} among struggling learners~\citep{prather2024}, as well as uncomprehending error-fixing loops associated with full-solution prompting~\citep{rahe2025}. However, existing studies largely focus on controlled tasks or aggregate usage patterns, leaving limited understanding of how students sequence AI assistance alongside independent attempts during ordinary coursework.

\subsection{Cognitive Offloading, Self-Regulation, and Academic Help-Seeking}
\label{sec:rw_offloading}

To explain how convenient external tools may reshape internal capabilities, HCI and cognitive science draw on \citet{risko2016cognitive}'s framework of \emph{cognitive offloading}, which describes the delegation of mental tasks to external tools as a trade-off between internal effort and tool reliability. Although offloading can improve immediate performance, it may weaken memory encoding and independent skill retention. In the context of GenAI, \citet{gerlich2025} linked frequent AI use to lower critical-thinking scores through cognitive offloading, while \citet{14} found that AI dependence negatively predicts critical thinking partly through cognitive fatigue. Information literacy buffered direct negative effects but intensified fatigue under high reliance. Similarly, a CHI study found that greater confidence in GenAI reduced critical-thinking effort, shifting cognitive work toward verification and integration~\citep{lee2025chi}. Experimental evidence also suggests risks of shallow processing: ChatGPT improved immediate task performance without enhancing knowledge transfer, indicating \emph{metacognitive laziness}~\citep{fan2024}, while a synthesis of AI-dialogue studies linked cognitive degradation to heuristic shortcuts~\citep{zhai2024}. Decision-making studies further show that AI-provided advice can lead individuals to override contextual cues and personal judgment~\citep{63}, although visible AI attribution may also produce undertrust in human--AI comparisons~\citep{38}.

Research on self-regulated learning (SRL) and academic help-seeking adds motivational nuance to these cognitive risks. GenAI usability improves problem-solving when supported by active self-regulation~\citep{15} and critical-thinking dispositions that encourage reflective and cautious engagement~\citep{22}. In AI-assisted writing, students showed strong self-management but weaker systematic self-monitoring~\citep{13}. Other studies link GenAI use to distinct user profiles---constructive, overreliant, and irresponsible~\citep{69}---and associate AI dependency with procrastination and cognitive failures~\citep{70}. Academic deadline stress~\citep{62} and social anxiety~\citep{66} may further encourage reliance on non-judgmental AI assistance. In computing education, LLMs have not entirely displaced traditional help sources, although effective prompting remains an unequally learned skill~\citep{hou2024}. Students also value LLM assistance during pre-deadline periods when human support is less accessible, while preferring guided hints over complete answers~\citep{denny2024}. However, existing typologies and surveys offer limited insight into how students shift between constructive and shortcut-oriented use under changing workload pressures, or how their stated verification intentions translate into actual checking practices.
\subsection{Collaborative Learning Ecologies, Technical Scaffolds, and Course Governance}
\label{sec:rw_cscw}

From a CSCW perspective, GenAI reshapes not only individual cognition but also classroom social dynamics and institutional norms. HCI and philosophical scholarship position smart agents along a continuum from passive tools to cooperative partners~\citep{56,57}, while collaborative learning research emphasizes reciprocal questioning, disagreement, and epistemic dialogue in small-group reasoning~\citep{58}. Emerging CSCL research highlights tensions in integrating GenAI into group orchestration, scripting, and shared learning agreements~\citep{hernandez2025}. Although learners value avoiding social friction through instant AI assistance~\citep{denny2024}, less is known about how defaulting to AI reshapes informal peer study, senior--junior mentoring, and classroom engagement.

Many HCI interventions address these risks at the software-interface level. Classroom deployments include CodeAid, which favors pseudocode and conceptual hints over direct solutions~\citep{9}; PAIGE, which converts textbook readings into personalized audio podcasts~\citep{10}; dialogic science chatbots~\citep{61}; and explainable intelligent tutoring hints~\citep{59}. However, tool-centric approaches face structural limits: students may leave guarded platforms for unrestricted commercial tools~\citep{9}, learners with lower need for cognition may skip optional explanations~\citep{59}, and bespoke LLM platforms require paid APIs and ongoing engineering maintenance that many departments cannot sustain.

Turning from software to course governance, educator-focused studies reveal substantial institutional friction. Framing post-ChatGPT course revision as \emph{emergency pedagogical design}, \citet{24} identified five barriers: fragmented departmental buy-in, policy crosswinds, fragile interventions, assessment observability gaps, and limited time and resources, with minority-serving institutions particularly affected. Global policy reviews~\citep{34} and multi-campus U.S. studies~\citep{49,50} similarly show that clear course-level guidance lags behind vague institutional rules. Disciplinary differences between STEM and non-STEM courses also challenge uniform bans~\citep{50}, highlighting the need for integrated ethical and pedagogical faculty readiness~\citep{16,60,67}. Under ambiguous rules, students may not consider chatbot assistance on assignments misconduct~\citep{35}, although personal integrity norms strongly shape adoption~\citep{68}. Given the limitations of automated AI detectors~\citep{36}, educators increasingly favor process-oriented grading~\citep{36,40}, transparent process reporting~\citep{29}, and low-cost prompt and lab guides that encourage collaborative programming practices~\citep{guner2025}. However, limited research examines how students experience the interaction between policy ambiguity and product-focused grading in routine coursework, or which low-infrastructure pedagogical reforms computing students consider practical.

\subsection{Structural Constraints and Pedagogical Adaptation in the Global South}
\label{sec:rw_globalsouth}

Most GenAI and HCI education research remains concentrated in well-resourced Global North universities, leaving developing computing ecosystems comparatively understudied. A multi-country survey by \citet{yusuf2024} showed that regional and cultural contexts shape ethical concerns and AI governance expectations. Comparing undergraduate computing students in the United States and Bangladesh, \citet{28} identified significant cross-national differences in subscription affordability, connectivity, institutional guidance, and usage attitudes. Studies from Sub-Saharan Africa~\citep{30}, India~\citep{12}, and Morocco~\citep{41} highlight related constraints, including uneven prior preparation, large classes, faculty shortages, outdated laboratory infrastructure, and unequal digital literacy. These conditions call for locally sustainable interventions rather than costly imported platforms.

Research on emergency remote teaching during COVID-19 further illustrates how infrastructure shapes technology-mediated instruction in Bangladesh and other low-resource settings. In Bangladesh, students faced barriers from mobile data costs and weak network quality despite device ownership~\citep{43}, while university instructors relied on low-cost, improvised adaptations amid the absence of emergency assessment policies~\citep{44}. Studies from other computing and low-resource contexts also highlight hardware inequities, online assessment challenges~\citep{45}, faculty training needs~\citep{46}, and fragile peer coordination under poor connectivity~\citep{23}. World Bank syntheses similarly warn that digital tools can widen inequality without human support and aligned pedagogy~\citep{32}. However, while Global South research has documented disparities in \emph{access}, less is known about how students in Bangladeshi computing programs use GenAI to navigate everyday instructional and resource constraints, and how these conditions intersect with study habits, peer interaction, and grading practices.

Taken together, existing scholarship separates cognitive, social, institutional, and infrastructural dimensions that operate jointly in authentic classrooms. Cognitive-offloading and computing lab studies document how uncritical GenAI reliance undermines skill acquisition, while CSCW and policy research examine instructor challenges and bespoke software tools; however, far less is known about how everyday workload rhythms, peer ecosystems, output-focused grading, and Global South resource constraints combine to shape student practices. Addressing this gap, we investigate undergraduate computer science and software engineering students across $11$ public and private universities in Bangladesh (Section~\ref{sec:methodology}) to examine how everyday study habits, help-seeking behaviors, social interactions, and local grading and resource environments interact---and to inform low-infrastructure interaction and assessment strategies suited to resource-constrained computing education (Section~\ref{sec:discussion}).

\section{Methodology}
\label{sec:methodology}

To address RQ1--RQ3, this study employed a sequential explanatory mixed-methods design combining an online survey ($N = 80$) with follow-up semi-structured interviews ($N = 10$, S1--S10) among undergraduate computing students in Bangladesh. Survey data were collected first to map broad behavioral and attitudinal patterns, and interviews were conducted afterward to probe emerging trends and underlying mechanisms in depth. Across both phases, data collection spanned five months from December 2025 to April 2026 and focused exclusively on undergraduate student perspectives.

\subsection{Context, Survey Recruitment, and Participants}
\label{sec:meth_participants}

The study centered on undergraduate Computer Science and Engineering (CSE) and Software Engineering (SE) programs, where programming-intensive core courses---such as Introductory Programming / Structured Programming Language (SPL), Object-Oriented Programming (OOP), Data Structures and Algorithms (DSA), Algorithms, Database Management Systems (DBMS), and Software Engineering---demand sustained analytical reasoning and independent problem-solving~\citep{9,11,17,20,21,28,71}.

\begin{figure}[htbp]
    \centering
    \includegraphics[width=\linewidth]{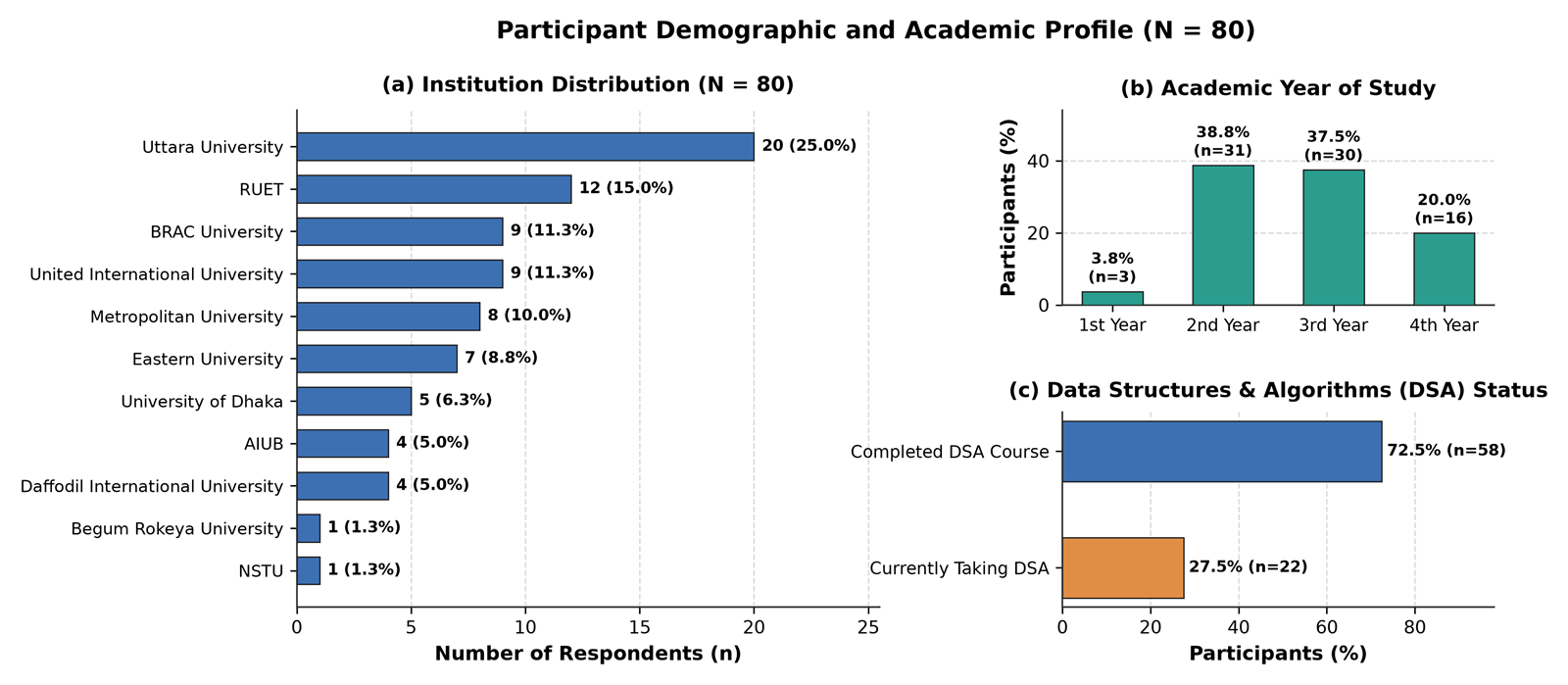}
    \caption{Participant demographic and academic profile across Bangladeshi institutions ($N = 80$): institutional distribution (a), academic year of study (b), and DSA course status (c).}
    \label{fig:sample_demographics}
\end{figure}

Survey participants were recruited through non-probabilistic convenience sampling entirely online via Google Forms, distributed across departmental mailing lists, course announcements, and student groups (Messenger, Discord, and university networks). We primarily targeted second-year and above undergraduates with multi-course programming experience, while also welcoming first-year students already enrolled in foundational programming coursework. Excluding two completely blank entries from 82 raw submissions yielded an analytic sample of $N = 80$ students spanning 11 public and private universities in Bangladesh (four public: $n = 19$, 23.8\%; seven private: $n = 61$, 76.2\%). Respondents were enrolled in BSc in CSE (92.5\%, $n = 74$) or BSc in Software Engineering (7.5\%, $n = 6$), across second-year (38.8\%, $n = 31$), third-year (37.5\%, $n = 30$), fourth-year (20.0\%, $n = 16$), and first-year (3.8\%, $n = 3$) cohorts; 72.5\% ($n = 58$) had completed a DSA course and 27.5\% ($n = 22$) were currently enrolled (Figure~\ref{fig:sample_demographics}).

\subsection{Survey Instrument Overview}
\label{sec:meth_instrument}

The author-developed English questionnaire was informed by computing-education and cognitive-offloading literature and pilot-tested with five undergraduate students prior to deployment to refine item clarity. Organized across five thematic sections (Sections A--E), it combined categorical single- and multiple-choice items, 5-point Likert scales (frequency, agreement, and policy support), an awareness routing filter, and an optional open-ended prompt (Table~\ref{tab:survey_overview}). To maintain analytical focus, Section~\ref{sec:findings} reports the core behavioral, cognitive, integrity, and policy constructs directly aligned with RQ1--RQ3 rather than exhaustively detailing every survey item.

\begin{table}[htbp]
\centering
\caption{High-level overview of the online student survey (Sections A--E).}
\label{tab:survey_overview}
\scriptsize
\setlength{\tabcolsep}{4pt}
\begin{tabular*}{\textwidth}{@{\extracolsep{\fill}}lp{6.4cm}l@{}}
\toprule
\textbf{Section} & \textbf{Title and Thematic Focus} & \textbf{Question Formats} \\
\midrule
Sec.~A & Background: university, degree program, academic year, core CS courses, and DSA status. & Short text, single/multi-select \\
Sec.~B & Study Habits \& Programming Practice: study hours, independent coding practice, initial workflow, habit shifts, and working without GenAI. & Ordinal, multi-select, 5-pt Likert \\
Sec.~C & Use of GenAI in Classwork \& Coding Assignments: tools, activities, frequency, interaction modes, benefits, skill loss/dependence, integrity norms, and checking. & Filter, multi-select, 5-pt Likert \\
Sec.~D & Classroom Practices, Course Design \& Policy: rule clarity, instructor guidance, preferred assessments, and classroom support. & 5-pt Likert (agree / support) \\
Sec.~E & GenAI, Learning, and Course Design: study habits, vulnerable course tasks, and improvement suggestions. & Open-ended prompt ($n = 51$) \\
\botrule
\end{tabular*}
\end{table}

\subsection{Semi-Structured Interviews}
\label{sec:meth_interviews}

Following the survey, we conducted semi-structured interviews with $N = 10$ undergraduate computing students (S1--S10) recruited via purposive and snowball sampling (through survey follow-up outreach and peer referrals) to balance institutional type and academic seniority across public ($n = 4$) and private ($n = 6$) universities (Table~\ref{tab:interview_participants}: one first-year, five second-year, three third-year, one fourth-year; 4 female, 6 male). An author-developed semi-structured interview guide was applied consistently across both online sessions via Google Meet ($n = 8$) and in-person sessions ($n = 2$), with interviews averaging approximately 40 minutes. All interviews were conducted in Bangla---participants' native language---to encourage candid reflection on study habits and assessment pressures. Prior to audio recording, researchers explained the study purpose and confidentiality safeguards and obtained both written consent (via Google Forms) and verbal consent.

\begin{table}[htbp]
\centering
\caption{Semi-structured interview participant profiles ($N = 10$).}
\label{tab:interview_participants}
\scriptsize
\setlength{\tabcolsep}{6pt}
\begin{tabular*}{\textwidth}{@{\extracolsep{\fill}}llll@{}}
\toprule
\textbf{Participant ID} & \textbf{Academic Year} & \textbf{Institution Type} & \textbf{Gender} \\
\midrule
S1  & 2nd year & Public  & Male   \\
S2  & 3rd year & Public  & Male   \\
S3  & 3rd year & Public  & Female \\
S4  & 1st year & Private & Male   \\
S5  & 4th year & Public  & Female \\
S6  & 3rd year & Private & Female \\
S7  & 2nd year & Private & Male   \\
S8  & 2nd year & Private & Male   \\
S9  & 2nd year & Private & Female \\
S10 & 2nd year & Private & Male   \\
\botrule
\end{tabular*}
\end{table}

\subsection{Data Preparation and Analysis}
\label{sec:meth_analysis}

\paragraph{Quantitative Analysis.}
After excluding two blank submissions ($N = 80$), sporadic item non-response ($<$3\% of closed-ended responses) was handled via rounded item-mean imputation for ordinal Likert scales and modal imputation for categorical items to retain a complete analytic matrix. Analyses combined descriptive statistics with non-parametric exploratory tests suited to ordinal scales: 17 Spearman rank-order correlations ($\rho$) and 6 Mann--Whitney $U$ comparisons (reported with rank-biserial effect sizes, $r$). Across all 23 hypothesis tests, $p$-values were adjusted using the Benjamini--Hochberg false discovery rate procedure ($q < .05$).

\paragraph{Qualitative Analysis.}
Audio recordings from all 10 interviews were transcribed and translated into English by three authors, who repeatedly cross-checked translations against the recordings to verify accuracy. Combined qualitative material---the 10 interview transcripts alongside the open-ended survey responses (Section~E, $n = 51$)---underwent purely inductive iterative thematic analysis without predefined categories: two authors independently read the texts repeatedly, conducted initial coding, grouped related codes, and drafted candidate sub-themes and themes; all three authors then collaboratively reviewed, verified, and finalized themes through repeated readings and consensus discussion.

\subsection{Triangulation and Ethical Considerations}
\label{sec:meth_ethics}

Methodological triangulation operated in two directions: survey patterns guided follow-up interview probing to uncover lived mechanisms behind statistical trends (including weak or null relationships), while qualitative accounts grounded quantitative policy preferences in everyday classroom realities.

The study received formal Institutional Review Board (IRB) approval prior to data collection. Participation in both phases was strictly voluntary and non-evaluative, with assurances that responses would remain confidential and would not be shared with course instructors. Survey responses were collected anonymously, and interview records were pseudonymized (S1--S10) before analysis.

\section{Findings}
\label{sec:findings}

This section presents integrated findings from the survey  and semi-structured interviews. We weave them together thematically to trace how students' everyday GenAI practices unfold across routine study, deadline pressure, peer collaboration, and course governance. Subsections~\ref{sec:findings_infrastructure}--\ref{sec:findings_culture} address \textbf{RQ1} and \textbf{RQ2}, while Subsection~\ref{sec:findings_governance} addresses \textbf{RQ3}. Table~\ref{tab:findings_descriptive} summarizes the descriptive distributions of the core $1$--$5$ Likert items, and Table~\ref{tab:exploratory_tests} consolidates the exploratory rank correlations and strategy-based group comparisons.

\begin{table}[htbp]
\centering
\caption{Descriptive summary of core survey constructs across thematic subsections ($N = 80$, $1$--$5$ Likert scale; percentages may not sum to $100.0\%$ due to rounding).}
\label{tab:findings_descriptive}
\scriptsize
\setlength{\tabcolsep}{3pt}
\begin{tabular*}{\textwidth}{@{\extracolsep{\fill}}lp{4.3cm}cccc@{}}
\toprule
\textbf{Item} & \textbf{Survey Statement / Construct} & \textbf{Disagree} & \textbf{Neutral} & \textbf{Agree} & \textbf{Mean $\pm$ SD} \\
\midrule
\multicolumn{6}{l}{\emph{Theme 1: Perceived Learning Utility and Support (\S\ref{sec:findings_infrastructure})}} \\
C6d & Helps continue working when stuck without other help & 11.3\% (9) & 10.0\% (8) & 78.8\% (63) & 4.05 $\pm$ 1.01 \\
C6a & Helps understand course concepts more clearly & 11.3\% (9) & 11.3\% (9) & 77.5\% (62) & 4.03 $\pm$ 1.08 \\
C6b & Explanations easier than textbooks or lecture slides & 8.8\% (7) & 21.3\% (17) & 70.0\% (56) & 3.98 $\pm$ 1.04 \\
B5e & More willing to tackle hard problems with backup support & 23.8\% (19) & 20.0\% (16) & 56.3\% (45) & 3.49 $\pm$ 1.23 \\
\midrule
\multicolumn{6}{l}{\emph{Theme 2: Cognitive Offloading, Skill Change, and Verification (\S\ref{sec:findings_offloading})}} \\
C7c & Saves time but reduces independent problem-solving & 8.8\% (7) & 25.0\% (20) & 66.3\% (53) & 3.75 $\pm$ 0.93 \\
C7d & Debugging skills have become weaker since GenAI use & 15.0\% (12) & 27.5\% (22) & 57.5\% (46) & 3.56 $\pm$ 0.99 \\
B6c & Less patience with difficult problems than before & 26.3\% (21) & 26.3\% (21) & 47.5\% (38) & 3.26 $\pm$ 1.23 \\
C7f & Feel dependent on GenAI for assignments & 23.8\% (19) & 31.3\% (25) & 45.0\% (36) & 3.31 $\pm$ 1.13 \\
B6a & Confident in problem-solving without GenAI (e.g., exams) & 31.3\% (25) & 23.8\% (19) & 45.0\% (36) & 3.18 $\pm$ 1.18 \\
B6b & Core programming skills are weaker than before GenAI & 26.3\% (21) & 32.5\% (26) & 41.3\% (33) & 3.20 $\pm$ 1.01 \\
C10a & Carefully test or review GenAI-generated code & 10.0\% (8) & 21.3\% (17) & 68.8\% (55) & 3.83 $\pm$ 0.99 \\
C10d & Cross-check important GenAI outputs with other sources & 10.0\% (8) & 15.0\% (12) & 75.0\% (60) & 3.94 $\pm$ 0.96 \\
\midrule
\multicolumn{6}{l}{\emph{Theme 3: Pressure, Procrastination, and Copying (\S\ref{sec:findings_pressure})}} \\
B5f & More likely to get distracted during study sessions & 25.0\% (20) & 17.5\% (14) & 57.5\% (46) & 3.51 $\pm$ 1.29 \\
B5b & More likely to postpone starting assignments & 37.5\% (30) & 22.5\% (18) & 40.0\% (32) & 3.00 $\pm$ 1.21 \\
C5f & Copy GenAI-generated answers with minimal changes & 37.5\% (30) & 30.0\% (24) & 32.5\% (26) & 2.86 $\pm$ 1.25 \\
C7b & Submitted AI-generated work without full understanding & 42.5\% (34) & 27.5\% (22) & 30.0\% (24) & 2.75 $\pm$ 1.29 \\
\midrule
\multicolumn{6}{l}{\emph{Theme 4: Policy Clarity, Integrity Norms, and Course Design (\S\ref{sec:findings_governance})}} \\
D1a & Courses currently provide clear rules on GenAI use & 41.3\% (33) & 33.8\% (27) & 25.0\% (20) & 2.80 $\pm$ 1.16 \\
D1b & Want concrete examples of acceptable/unacceptable use & 16.3\% (13) & 30.0\% (24) & 53.8\% (43) & 3.55 $\pm$ 1.18 \\
C8a & Submitting full AI solution as own is misconduct & 18.8\% (15) & 22.5\% (18) & 58.8\% (47) & 3.70 $\pm$ 1.29 \\
C8c & Unsure whether own GenAI use is acceptable & 27.5\% (22) & 36.3\% (29) & 36.3\% (29) & 3.10 $\pm$ 1.10 \\
C8d & Observed peers crossing line into misconduct & 11.3\% (9) & 30.0\% (24) & 58.8\% (47) & 3.69 $\pm$ 1.05 \\
C8e & Used GenAI at least once outside course rules & 27.5\% (22) & 30.0\% (24) & 42.5\% (34) & 3.23 $\pm$ 1.22 \\
D2b & Support guided AI exploration labs & 8.8\% (7) & 22.5\% (18) & 68.8\% (55) & 3.88 $\pm$ 1.00 \\
D2f & Support assessments focusing on process and reasoning & 12.5\% (10) & 20.0\% (16) & 67.5\% (54) & 3.85 $\pm$ 1.10 \\
D2a & Support AI-free lab or practice sessions & 20.0\% (16) & 13.8\% (11) & 66.3\% (53) & 3.69 $\pm$ 1.30 \\
D2e & Support grading intermediate steps or drafts & 13.8\% (11) & 20.0\% (16) & 66.3\% (53) & 3.68 $\pm$ 1.09 \\
D2d & Support submitting brief descriptions of GenAI use & 15.0\% (12) & 18.8\% (15) & 66.3\% (53) & 3.68 $\pm$ 1.11 \\
\botrule
\end{tabular*}
\end{table}

\subsection{From Occasional Tool to Everyday Study Infrastructure}
\label{sec:findings_infrastructure}

\begin{figure}[htbp]
    \centering
    \includegraphics[width=0.92\linewidth]{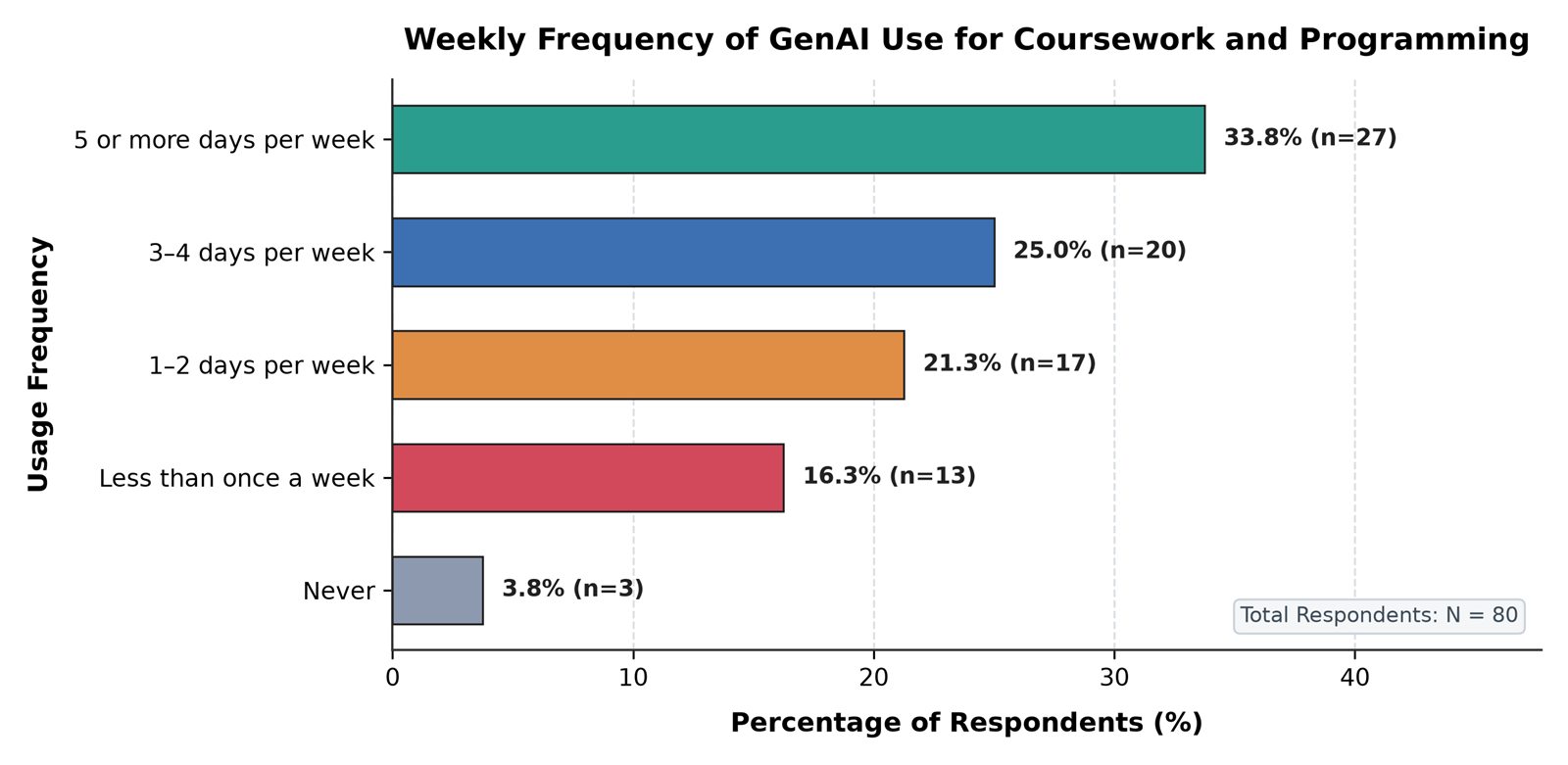}
    \caption{Weekly frequency of GenAI use for coursework and programming tasks during a typical semester week ($N = 80$).}
    \label{fig:genai_usage_frequency}
\end{figure}

\begin{figure}[htbp]
    \centering
    \includegraphics[width=\linewidth]{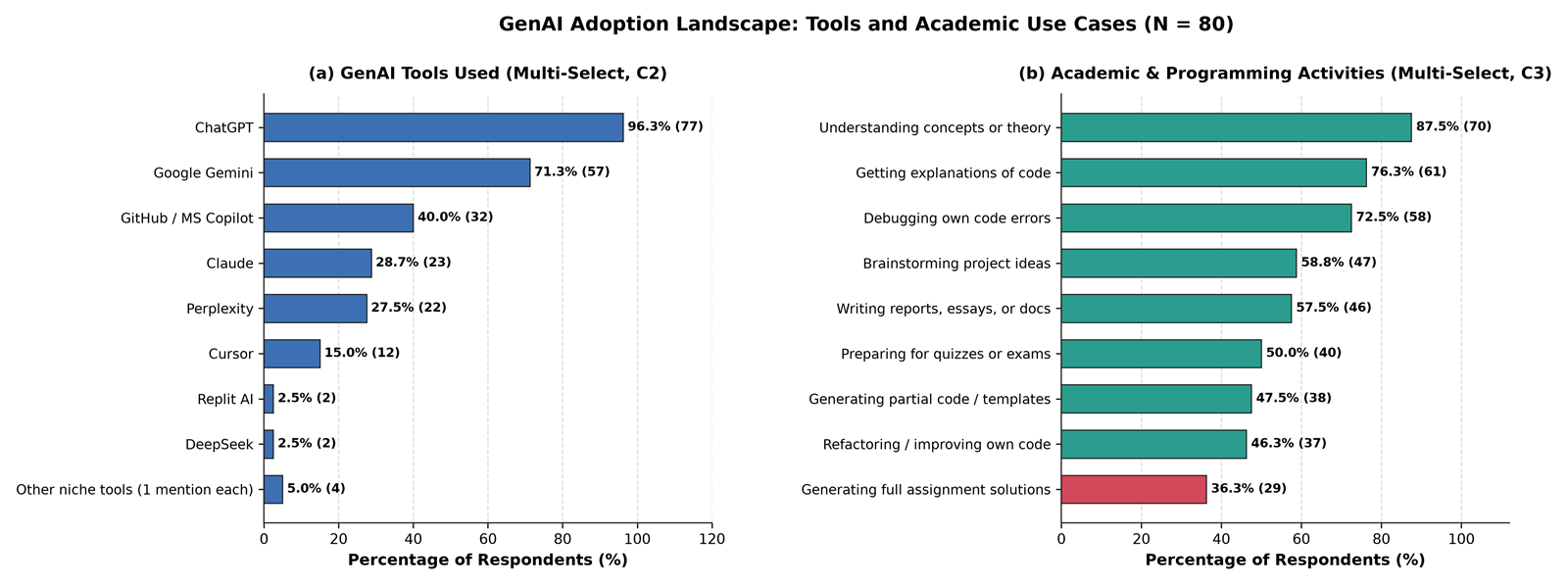}
    \caption{Generative AI tools adopted (a) and primary academic or programming activities reported by respondents (b) ($N = 80$, multi-select).}
    \label{fig:genai_tools_activities}
\end{figure}

Survey findings show that GenAI has moved beyond occasional or emergency assistance into routine academic practice. During a typical semester week, 33.8\% ($n = 27$) of respondents reported using GenAI five or more days per week and another 25.0\% ($n = 20$) used it three to four days per week---meaning nearly three-fifths (58.8\%) integrated these tools into at least half of their study week (Figure~\ref{fig:genai_usage_frequency}). A further 21.3\% ($n = 17$) used GenAI one to two days per week, 16.3\% ($n = 13$) less than once a week, and only 3.8\% ($n = 3$) never used it. Across tools and activities (Figure~\ref{fig:genai_tools_activities}), ChatGPT was nearly ubiquitous (96.3\%, $n = 77$), followed by Google Gemini (71.3\%, $n = 57$), GitHub or Microsoft Copilot (40.0\%, $n = 32$), Claude (28.7\%, $n = 23$), Perplexity (27.5\%, $n = 22$), and Cursor (15.0\%, $n = 12$). Crucially, students reported using GenAI most heavily for conceptual scaffolding---understanding concepts or theory (87.5\%, $n = 70$), getting code explanations (76.3\%, $n = 61$), and debugging errors in their own code (72.5\%, $n = 58$)---alongside brainstorming project ideas (58.8\%, $n = 47$) and drafting reports or documentation (57.5\%, $n = 46$), whereas generating full assignment solutions was substantially less common (36.3\%, $n = 29$).

Interview accounts explain why GenAI has become embedded as an everyday academic infrastructure rather than a mere shortcut. Participants consistently turned to GenAI as a first-line explainer in concept-heavy courses such as calculus, discrete mathematics, and data structures and algorithms (DSA), particularly when lecture slides were brief or instructor access outside class was limited. S1 relied on GenAI to unpack small but conceptually dense steps in calculus and DSA, while S2 copied textbook or slide passages into chat prompts to request simplified, example-driven explanations. S4 framed this reliance directly around local resource gaps, noting that when neither instructors nor clear references were readily accessible, AI served as a practical substitute channel. Survey ratings strongly corroborate this compensatory role (Table~\ref{tab:findings_descriptive}): 77.5\% agreed that GenAI clarifies course concepts (C6a, Mean = 4.03), and 70.0\% found AI explanations easier to follow than textbooks or lecture slides (C6b, Mean = 3.98).

Beyond formal coursework, GenAI enabled self-directed technical exploration when beginner-friendly documentation felt scarce. As S1 explained:

\begin{quote}
``I love to explore technologies a lot. I specially do some software projects with new stacks on my own from my passion and like learn how they works, and GenAIs are the biggest friend here, cuz I don't find beginner friendly resources most of the time. But using GenAI like ChatGPT and Claude I can explore all these without minimum hassle.''
\end{quote}

GenAI also sustained study momentum during solitary work. In the survey, 78.8\% ($n = 63$, Mean = 4.05, SD = 1.01) agreed that GenAI helps them continue working when stuck without other help (C6d). S6 captured how this lowered social barriers to persistence:

\begin{quote}
``One can continue study alone without depending on someone else, like seniors' notes or understanding from good students.''
\end{quote}

Similarly, 56.3\% ($n = 45$, Mean = 3.49, SD = 1.23) reported greater willingness to attempt difficult problems because GenAI provided reliable backup support (B5e), although 23.8\% ($n = 19$) disagreed---showing that perceived scaffolding was not uniform. For learners like S5 and S8, however, that safety net reduced fear of unfamiliar topics and prevented early abandonment during independent IoT and software projects:

\begin{quote}
``A problem can be difficult to me, or it can be very new to me but I don't fear much now. Cause I know if I can't understand even after trying, I will have the help from AI.'' (S5)
\end{quote}

\begin{quote}
``In my free time I like to do IoT projects. Before being comfortable with GenAIs, I used to struggle a lot to learn these things, need to depend on others expert or resources, sometimes got help, sometimes not. And sometimes I got frustrated and stopped running after these. But now I can independently learn things and whatever I want to build I just dive into this with GenAI.'' (S8)
\end{quote}

\subsection{From Persistent Problem-Solving to Cognitive Offloading: Help-Seeking Timing Over Frequency}
\label{sec:findings_offloading}

\begin{figure}[htbp]
    \centering
    \includegraphics[width=\linewidth]{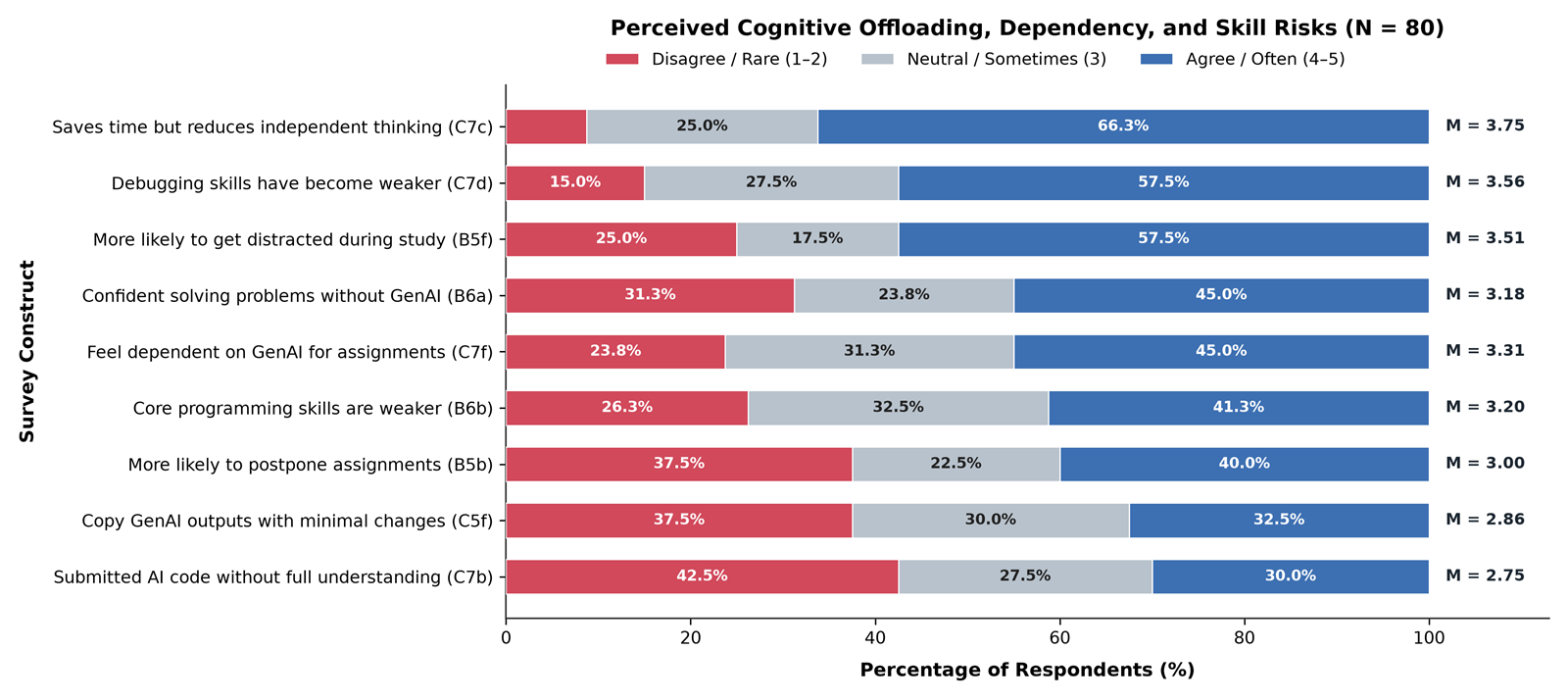}
    \caption{Distribution of perceived cognitive offloading, dependency, copying, and skill-change items ($N = 80$, $1$--$5$ Likert scale).}
    \label{fig:offloading_overview}
\end{figure}

Although students valued GenAI's accessibility, both survey and interview data revealed a parallel shift from sustained, independent struggle toward cognitive offloading. Two-thirds of respondents (66.3\%, $n = 53$, Mean = 3.75, SD = 0.93) agreed that GenAI saves time at the cost of reducing independent problem-solving (C7c), and 57.5\% ($n = 46$, Mean = 3.56) felt their debugging skills had weakened (C7d). Figure~\ref{fig:offloading_overview} brings together all nine offloading, dependency, and skill-risk items, showing a nuanced landscape rather than uniform decline: while cognitive-offloading and study-distraction concerns exceeded 57\%, respondents were visibly divided on exam confidence without GenAI (B6a: 45.0\% confident vs.\ 31.3\% unconfident), assignment dependency (C7f: 45.0\% dependent vs.\ 23.8\% not dependent), and perceived erosion of core programming skills (B6b: 41.3\% weaker vs.\ 26.3\% disagree and 32.5\% neutral).

\begin{figure}[htbp]
    \centering
    \includegraphics[width=0.95\linewidth]{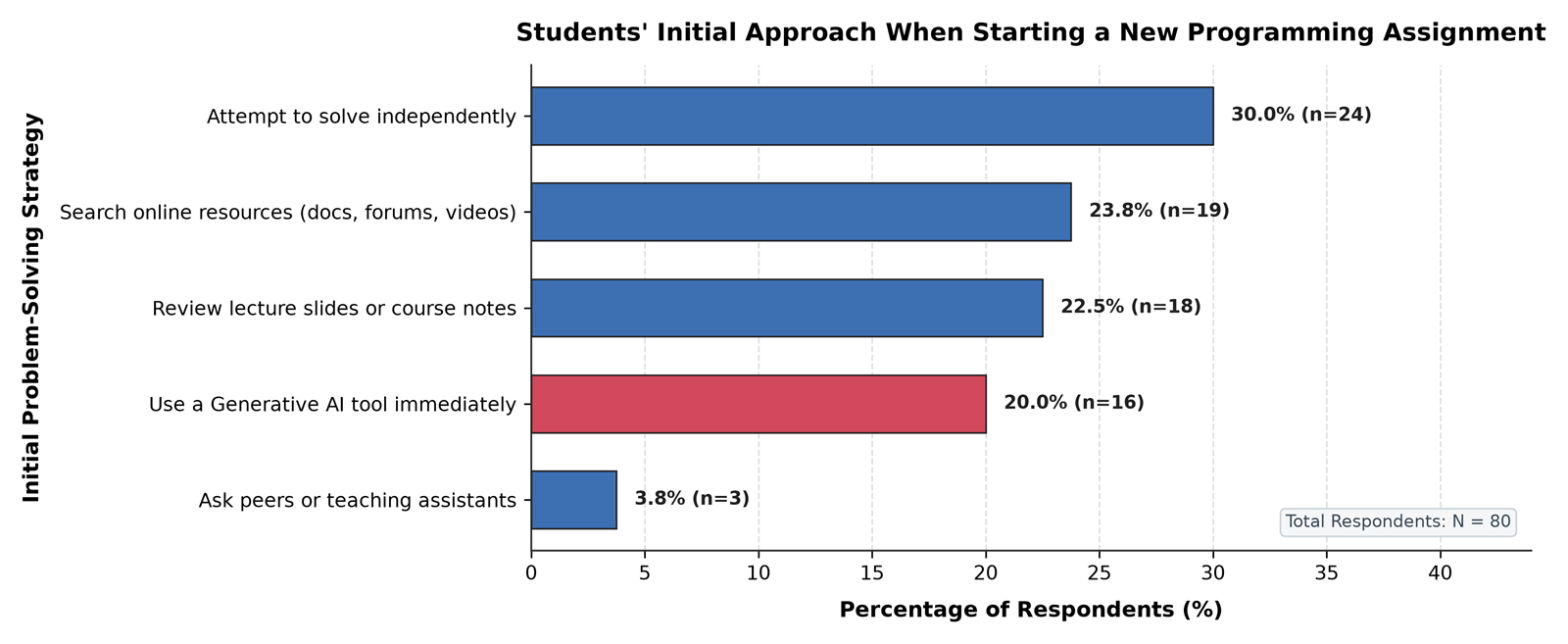}
    \caption{Students' initial problem-solving strategy when starting a new programming assignment ($N = 80$).}
    \label{fig:assignment_start_strategy}
\end{figure}

\begin{figure}[htbp]
    \centering
    \includegraphics[width=0.88\linewidth]{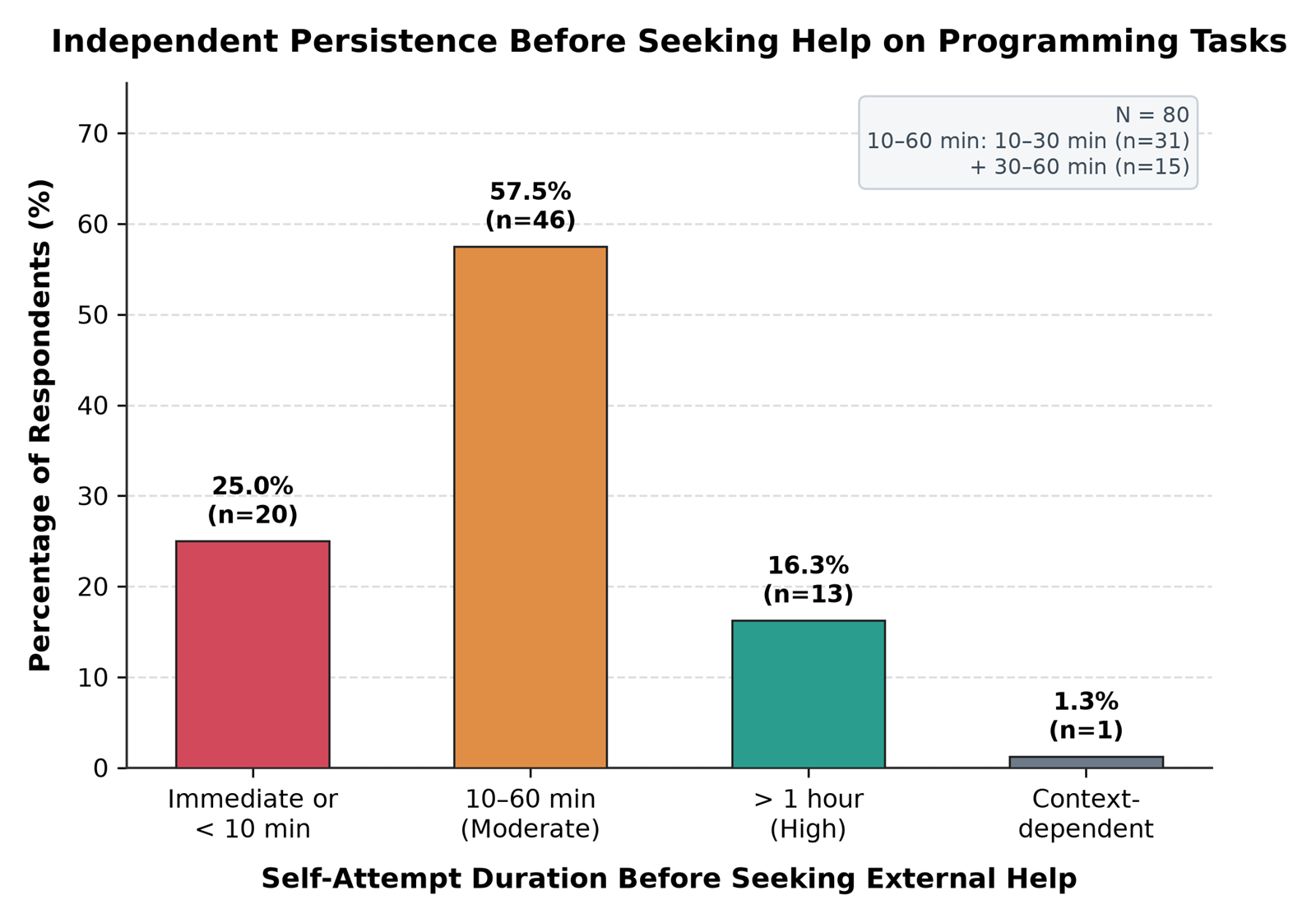}
    \caption{Independent self-attempt duration before seeking external help on programming problems ($N = 80$).}
    \label{fig:time_to_seek_help}
\end{figure}

To understand why some students felt diminished while others retained confidence, we examined \emph{when} students seek help. When starting a new programming assignment (Figure~\ref{fig:assignment_start_strategy}), trying independently remained the plurality choice (30.0\%, $n = 24$), followed by searching online documentation or tutorials (23.8\%, $n = 19$) and reviewing lecture notes (22.5\%, $n = 18$). Yet one-fifth of students (20.0\%, $n = 16$) reported opening a GenAI tool immediately as their very first step, whereas only 3.8\% ($n = 3$) approached peers or teaching assistants. In terms of persistence before seeking external help (Figure~\ref{fig:time_to_seek_help}), 57.5\% ($n = 46$) worked independently for 10--60 minutes (31 for 10--30 min; 15 for 30--60 min), 16.3\% ($n = 13$) persisted beyond one hour, 25.0\% ($n = 20$) sought help immediately or within 10 minutes, and 1.3\% ($n = 1$) reported that persistence depended on perceived closeness to a solution.

\begin{figure}[htbp]
    \centering
    \includegraphics[width=\linewidth]{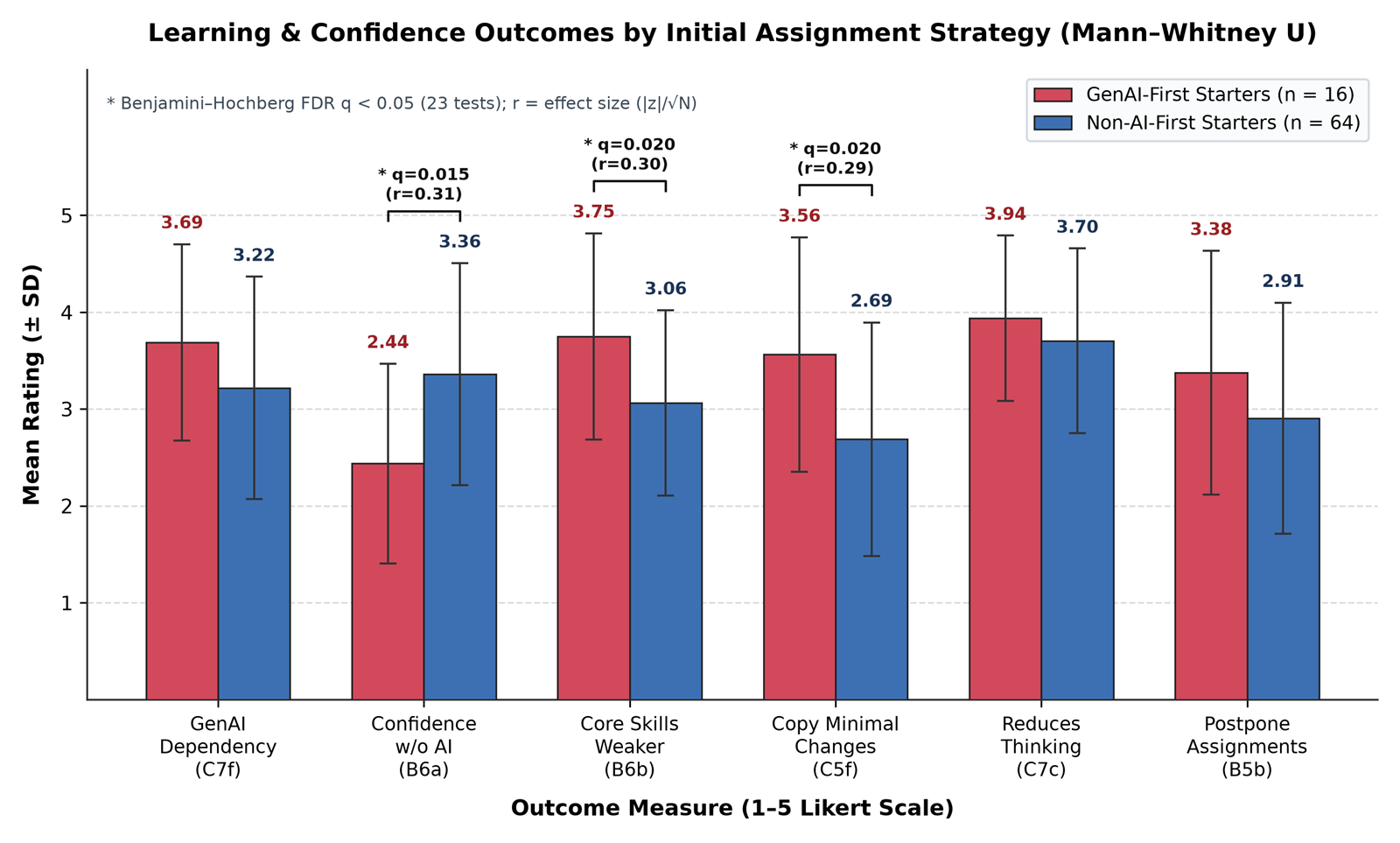}
    \caption{Comparison of learning, copying, and confidence outcomes between GenAI-first ($n = 16$) and non-AI-first ($n = 64$) assignment starters (Mann--Whitney $U$ tests with BH-FDR $q$-values).}
    \label{fig:strategy_comparison}
\end{figure}

Crucially, exploratory inferential tests (Table~\ref{tab:exploratory_tests}; Benjamini--Hochberg FDR across 23 tests) reveal that \textbf{help-seeking timing, rather than raw weekly usage frequency, differentiates self-reported skill outcomes}. First, as an important null finding, weekly GenAI frequency (C4) showed no statistically significant association with either exam confidence without GenAI (B6a: $\rho = -0.031, q = 0.786$) or perceived core skill weakening (B6b: $\rho = +0.130, q = 0.304$). By contrast, comparing \emph{GenAI-first starters} ($n = 16$) against \emph{non-AI-first starters} ($n = 64$) via Mann--Whitney $U$ tests (Figure~\ref{fig:strategy_comparison}) uncovered three medium-sized, FDR-significant differences: GenAI-first starters reported markedly lower confidence without AI (B6a: $2.44 \pm 1.03$ vs.\ $3.36 \pm 1.15$, $z = -2.79, r = 0.312, q = 0.015$), stronger perceived skill weakening (B6b: $3.75 \pm 1.06$ vs.\ $3.06 \pm 0.96$, $z = +2.65, r = 0.296, q = 0.020$), and higher minimal-change copying (C5f: $3.56 \pm 1.21$ vs.\ $2.69 \pm 1.21$, $z = +2.62, r = 0.293, q = 0.020$). Equally informative is what did \emph{not} differ between these groups: GenAI-first and non-AI-first students did not diverge significantly on general assignment dependency (C7f, $q = 0.217$), reduced thinking (C7c, $q = 0.444$), or procrastination (B5b, $q = 0.253$), indicating that time pressure and convenience tensions affect students across starting strategies.

Inverse relationships with persistence reinforced this timing pattern: students who persisted longer before seeking help (B4, $n = 79$) reported higher confidence without GenAI ($\rho = +0.276, q = 0.026$), lower perceived skill loss ($\rho = -0.272, q = 0.027$), and less minimal-change copying ($\rho = -0.290, q = 0.020$), whereas persistence showed no significant link with general dependency ($q = 0.119$) or perceived thinking reduction ($q = 0.762$). These Mann--Whitney results remained robust in sensitivity checks excluding one suspected duplicate and two straight-lining cases ($N = 77$: B6a $p = 0.0043$, B6b $p = 0.0112$, C5f $p = 0.0119$).

Interview participants articulated how skipping early struggle reshaped patience, strategy exploration, and memory retention. Nearly half of survey respondents (47.5\%, $n = 38$, B6c) noted declining patience for difficult tasks, echoed directly by S7:

\begin{quote}
``Previously I used to think of a problem for hours after hours. But now I don't feel like sitting on a problem for an hour, and I feel like my patience and logic has weakened.''
\end{quote}

Across interviews, S1, S2, S5, S6, and S8 described bypassing textbooks and iterative trial-and-error in favor of requesting optimal code directly from AI---even as a subset noted that structured prompting could help decompose overwhelming tasks. Consistent with the 26.3\% of respondents who rejected skill weakening, S10 illustrated how early persistence and selective AI use preserve core competence:

\begin{quote}
``I began problem solving in a group where we worked long hours on our own solutions, which built my core skills. Now AI makes debugging and understanding concepts much easier, giving me more time for logic building while I still write programming assignments myself.''
\end{quote}

Almost all interviewees worried about shallower retention when problem-solving shifted from mental recall to chat prompts:

\begin{quote}
``No matter how well I understand, I don't remember it as much. Before, without AI, what I learned in class and from books still stayed in my memory, but now it doesn't stay the same. Earlier I used to go deeper and think a lot, but now I forget after a while --- if it's not in chat history, it feels like I lost it.'' (S5 and S9)
\end{quote}

A sharp tension also emerged between stated verification norms and actual behavior. In the survey, 68.8\% ($n = 55$, C10a, Mean = 3.83) claimed they carefully test or review GenAI code before using it, and 75.0\% ($n = 60$, C10d, Mean = 3.94) reported cross-checking important outputs. Yet statistically, self-reported code verification (C10a) exhibited virtually zero correlation with minimal-change copying (C5f: $\rho = -0.058, p = 0.611, q = 0.669$), and interviewees admitted that while some engaged in selective verification when outputs seemed uncertain, checking was frequently skipped under tight deadlines whenever responses appeared plausible.

\subsection{Academic Pressure, Procrastination, and ``Survival-Oriented'' GenAI Use}
\label{sec:findings_pressure}

Both interviews and correlations demonstrate that students' GenAI practices are not static traits; rather, they oscillate with academic workload. During calm weeks, participants used AI primarily for explanations and concept clarification. As quizzes, assignments, and lab finals clustered together, interactions shifted from detailed exploration toward identifying key topics, generating concise summaries, and seeking rapid solutions for task completion:

\begin{quote}
``During the weeks of semester pressure like many quizzes, assignments, lab finals etc are hold, I cannot pass all of these without the help of AI, and those time I just ask the answer of the questions, don't even try to understand, just write it down to the script.'' (S5)
\end{quote}

Interviewees framed this shift not as deliberate dishonesty, but as pragmatic survival under heavy assessment loads. Survey patterns reflect this conditional reality (Table~\ref{tab:findings_descriptive}, Figure~\ref{fig:offloading_overview}). For copying GenAI outputs with minimal changes (C5f, Mean = 2.86, SD = 1.25), responses split roughly into thirds: 32.5\% ($n = 26$) reported frequent copying (ratings 4--5), 37.5\% ($n = 30$) reported infrequent copying (ratings 1--2), and 30.0\% ($n = 24$) remained neutral. Similarly, 30.0\% ($n = 24$, C7b, Mean = 2.75) acknowledged submitting AI-generated work without fully understanding key parts, while 42.5\% ($n = 34$) disagreed. Procrastination (B5b) showed an equally divided split: 40.0\% ($n = 32$) agreed that GenAI made them more likely to postpone assignments, whereas 37.5\% ($n = 30$) disagreed (22.5\% neutral, Mean = 3.00, SD = 1.21). At the same time, 57.5\% ($n = 46$, B5f, Mean = 3.51) reported getting more easily distracted between AI chats and other apps during study sessions.

  \begin{figure}[htbp]
    \centering
    \includegraphics[width=\linewidth]{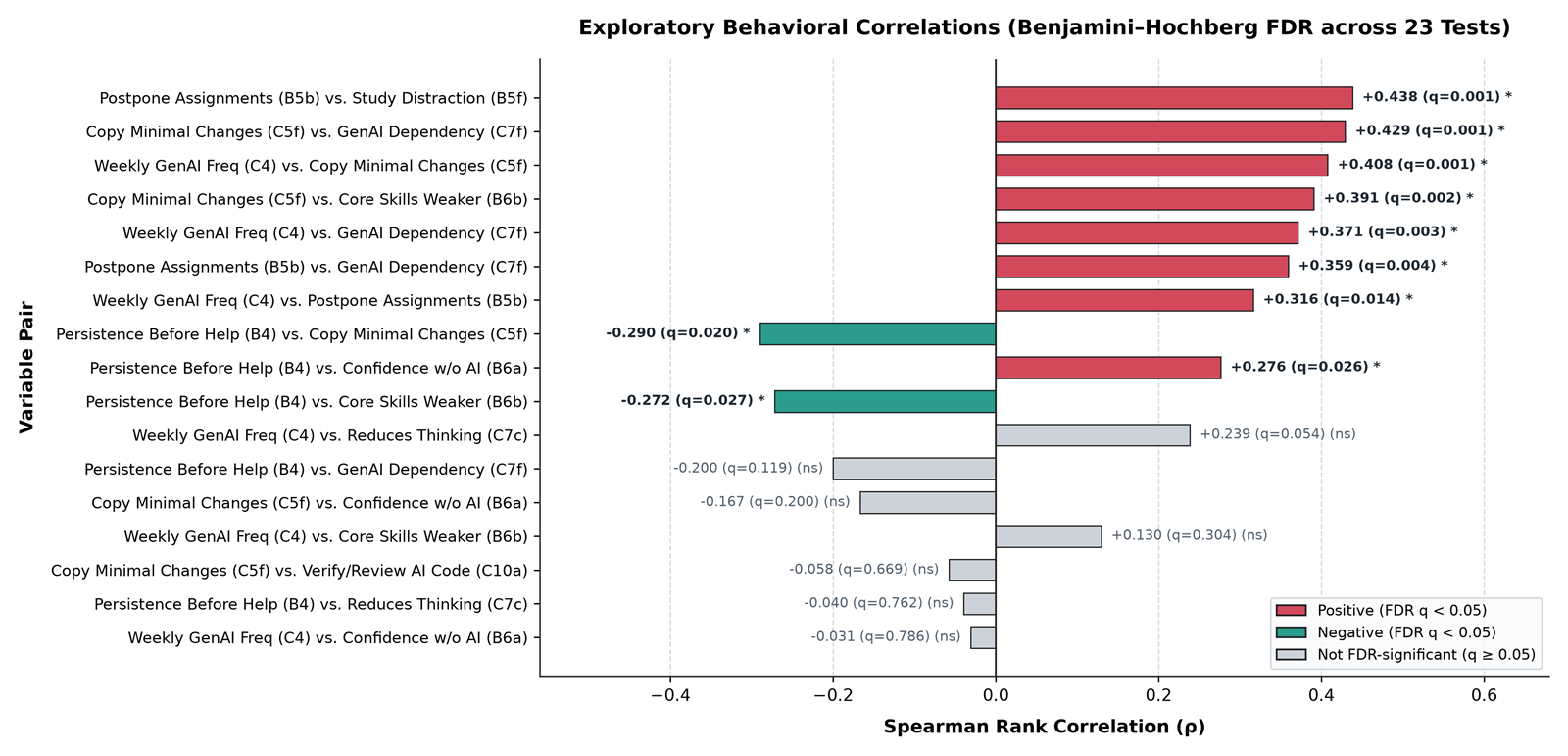}
    \caption{Spearman rank correlations across all 17 tested variable pairs, distinguishing positive, inverse, and non-significant relationships after BH-FDR adjustment across 23 tests.}
    \label{fig:behavioral_correlations}
\end{figure}

Correlation analyses (Figure~\ref{fig:behavioral_correlations}, Table~\ref{tab:exploratory_tests}) expose two reinforcing behavioral loops behind these survival practices. First, in a \emph{copying--dependency loop}, more frequent copying (C5f) correlated positively with higher weekly usage (C4: $\rho = +0.408, q = 0.001$), stronger perceived skill weakening (B6b: $\rho = +0.391, q = 0.002$), and higher assignment dependency (C7f: $\rho = +0.429, q < 0.001$). Second, in a \emph{procrastination--distraction loop}, postponing assignments (B5b) correlated positively with study distraction (B5f: $\rho = +0.438, q < 0.001$), GenAI dependency (C7f: $\rho = +0.359, q = 0.004$), and weekly usage (C4: $\rho = +0.316, q = 0.014$). Conversely, as a borderline null result, the modest positive trend between weekly frequency (C4) and perceived reduction in independent thinking (C7c: $\rho = +0.239$, raw $p = 0.033$) did not survive BH-FDR adjustment ($q = 0.054$), reinforcing that frequency alone does not drive offloading.

Interviewees explained how AI created a psychological buffer---``fallback security''---that lowered the urgency to start early, even among students intending to stay disciplined:

\begin{quote}
``In the last two semesters, almost all work was started at the last moment\ldots{} Because I think ChatGPT exists, so no problem, no matter when I start.'' (S1; echoed by S2, S3, and S4)
\end{quote}

\begin{quote}
``Each semester I get determined to start my study, assignment, project and exam preparation from the beginning\ldots{} But I don't know why I cannot do it, I think I subconsciously feel comfortable with AI to start things at the last moment.'' (S7)
\end{quote}

Over time, participants such as S4 and S9 described emotional reliance alongside lower confidence when facing tasks without AI assistance, consolidating GenAI's shift from optional aid to perceived necessity under pressure.

\begin{table}[htbp]
\centering
\caption{Exploratory Spearman rank correlations and Mann--Whitney $U$ group comparisons with Benjamini--Hochberg FDR $q$-values across 23 tests ($n = 80$; $n = 79$ for B4 correlations). Bold rows indicate $q < 0.05$ (FDR*).}
\label{tab:exploratory_tests}
\scriptsize
\setlength{\tabcolsep}{2.5pt}
\begin{tabular*}{\textwidth}{@{\extracolsep{\fill}}lp{3.8cm}ccc@{}}
\toprule
\textbf{Pair / Item} & \textbf{Comparison / Direction} & \textbf{Statistic} & \textbf{Raw $p$} & \textbf{FDR $q$} \\
\midrule
\multicolumn{5}{l}{\emph{Panel A: Selected Spearman Rank Correlations ($\rho$)}} \\
\textbf{B5b vs.\ B5f} & Postpone $\leftrightarrow$ Distraction (+) & $\rho = +0.438$ & 0.0000 & \textbf{0.0008} \\
\textbf{C5f vs.\ C7f} & Copying $\leftrightarrow$ Dependency (+) & $\rho = +0.429$ & 0.0001 & \textbf{0.0008} \\
\textbf{C4 vs.\ C5f} & Weekly usage $\leftrightarrow$ Copying (+) & $\rho = +0.408$ & 0.0002 & \textbf{0.0013} \\
\textbf{C5f vs.\ B6b} & Copying $\leftrightarrow$ Skills weaker (+) & $\rho = +0.391$ & 0.0003 & \textbf{0.0019} \\
\textbf{C4 vs.\ C7f} & Weekly usage $\leftrightarrow$ Dependency (+) & $\rho = +0.371$ & 0.0007 & \textbf{0.0032} \\
\textbf{B5b vs.\ C7f} & Postpone $\leftrightarrow$ Dependency (+) & $\rho = +0.359$ & 0.0011 & \textbf{0.0041} \\
\textbf{C4 vs.\ B5b} & Weekly usage $\leftrightarrow$ Postpone (+) & $\rho = +0.316$ & 0.0043 & \textbf{0.0140} \\
\textbf{B4 vs.\ C5f} & Persistence $\leftrightarrow$ Copying ($-$) & $\rho = -0.290$ & 0.0095 & \textbf{0.0199} \\
\textbf{B4 vs.\ B6a} & Persistence $\leftrightarrow$ Confidence (+) & $\rho = +0.276$ & 0.0137 & \textbf{0.0262} \\
\textbf{B4 vs.\ B6b} & Persistence $\leftrightarrow$ Skills weaker ($-$) & $\rho = -0.272$ & 0.0155 & \textbf{0.0274} \\
C4 vs.\ C7c & Usage $\leftrightarrow$ Less thinking (ns) & $\rho = +0.239$ & 0.0331 & 0.0544 \\
C4 vs.\ B6b & Usage $\leftrightarrow$ Skills weaker (ns) & $\rho = +0.130$ & 0.2510 & 0.3038 \\
C5f vs.\ C10a & Copying $\leftrightarrow$ Review AI code (ns) & $\rho = -0.058$ & 0.6112 & 0.6694 \\
C4 vs.\ B6a & Usage $\leftrightarrow$ Confidence (ns) & $\rho = -0.031$ & 0.7861 & 0.7861 \\
\midrule
\multicolumn{5}{l}{\emph{Panel B: Group Comparisons (GenAI-First $n = 16$ vs.\ Non-AI-First $n = 64$)}} \\
\textbf{B6a} & Confidence ($2.44$ vs.\ $3.36$) & $U=287.5, z=-2.79, r=.31$ & 0.0053 & \textbf{0.0153} \\
\textbf{B6b} & Skills weaker ($3.75$ vs.\ $3.06$) & $U=301.0, z=+2.65, r=.30$ & 0.0081 & \textbf{0.0199} \\
\textbf{C5f} & Copying ($3.56$ vs.\ $2.69$) & $U=300.0, z=+2.62, r=.29$ & 0.0088 & \textbf{0.0199} \\
C7f & Dependency ($3.69$ vs.\ $3.22$) & $U=399.0, z=+1.40, r=.16$ & 0.1601 & 0.2165 \\
B5b & Postpone ($3.38$ vs.\ $2.91$) & $U=408.0, z=+1.29, r=.14$ & 0.1977 & 0.2527 \\
C7c & Less thinking ($3.94$ vs.\ $3.70$) & $U=444.5, z=+0.87, r=.10$ & 0.3860 & 0.4440 \\
\botrule
\end{tabular*}
\end{table}

\subsection{Shifts in Learning Culture, Help-Seeking Ecologies, and Human Interaction}
\label{sec:findings_culture}

Beyond individual study habits, GenAI reshaped the social ecology of university learning. Triangulating with B3 (Figure~\ref{fig:assignment_start_strategy}), only 3.8\% ($n = 3$) of respondents turned first to peers or teaching assistants when starting an assignment---more than five times fewer than the 20.0\% ($n = 16$) who turned directly to GenAI. Whereas 78.8\% (C6d) welcomed being able to continue studying alone without waiting on others (as S6 noted earlier regarding independence from seniors' notes), S1 identified this displacement of human interaction as GenAI's deepest long-term cost:

\begin{quote}
``The worst habit is that human interaction has almost disappeared. Student-teacher, senior-junior, and friend interactions have all decreased in learning. We've also reduced group study a lot. Attention in class has decreased because whatever the teacher teaches, AI is always there---I feel I can just learn it later using AI.''
\end{quote}

This observation also aligns with the 57.5\% (B5f) of respondents who reported heightened distraction during study sessions: assuming AI can always clarify concepts after class weakens both real-time lecture engagement and peer-based collaborative learning.

\subsection{Negotiating Responsible GenAI Use Through Structure, Guidance, and Assessment Design}
\label{sec:findings_governance}

\begin{figure}[htbp]
    \centering
    \includegraphics[width=\linewidth]{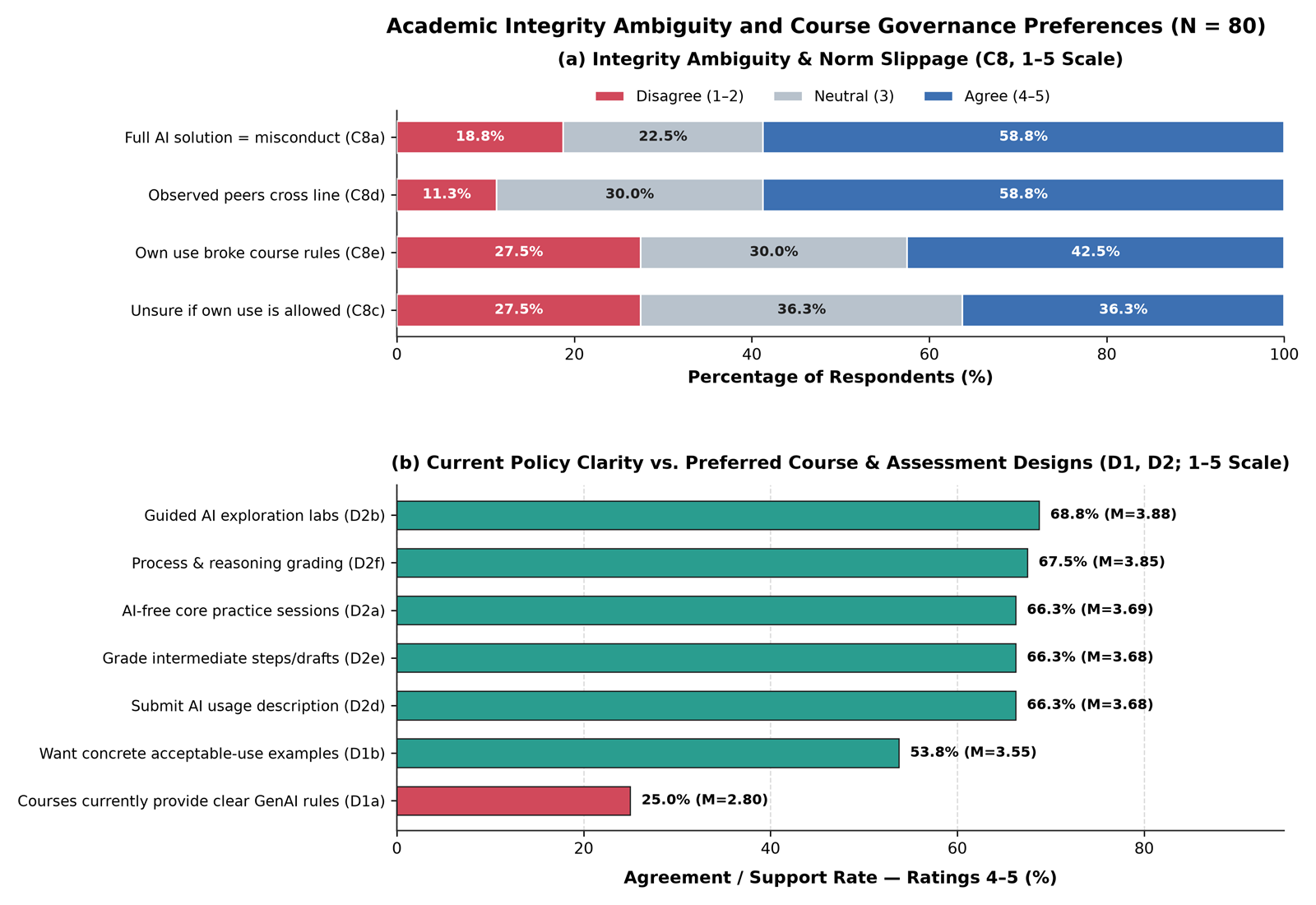}
    \caption{Academic integrity ambiguity and norm slippage (a) alongside current policy clarity and preferred course governance or assessment designs (b) ($N = 80$, $1$--$5$ Likert scale).}
    \label{fig:policy_integrity}
\end{figure}

Despite concerns over declining persistence and peer interaction, students rejected outright prohibition of GenAI. Instead, both survey and interview data point to an institutional policy vacuum fueling norm ambiguity, paired with strong student support for structured, process-oriented pedagogy (Figure~\ref{fig:policy_integrity}, Table~\ref{tab:findings_descriptive}).

First, only 25.0\% ($n = 20$) of respondents agreed that their courses currently provide clear rules on acceptable GenAI use (D1a, Mean = 2.80, SD = 1.16), whereas 41.3\% ($n = 33$) disagreed and 33.8\% ($n = 27$) were neutral. Over half (53.8\%, $n = 43$, D1b, Mean = 3.55) requested concrete examples of acceptable and unacceptable use; S10 similarly noted that broad bans on ``AI in writing'' without detailed boundaries or accessible instructor clarification leave uncertain students dependent on AI. In the absence of clear guidance, ethical boundaries blurred (C8, Figure~\ref{fig:policy_integrity}a): while 58.8\% ($n = 47$) agreed that submitting a fully AI-generated solution constitutes academic misconduct (C8a), 18.8\% ($n = 15$) disagreed; 36.3\% ($n = 29$) were unsure whether their own practices were acceptable (C8c, with another 36.3\% neutral); 58.8\% ($n = 47$) had observed peers crossing integrity boundaries (C8d); and 42.5\% ($n = 34$) acknowledged using GenAI at least once in ways that might violate course rules (C8e).

Second, rather than blanket bans, roughly two-thirds of students favored balanced course and assessment redesigns (Figure~\ref{fig:policy_integrity}b): guided AI exploration labs focused on comparing alternative solutions (D2b: 68.8\%, Mean = 3.88), assessments emphasizing reasoning and process over final output (D2f: 67.5\%, Mean = 3.85), AI-free lab sessions to practice core skills (D2a: 66.3\%, Mean = 3.69), grading intermediate drafts and test cases (D2e: 66.3\%, Mean = 3.68), and requiring brief descriptions of how GenAI was used (D2d: 66.3\%, Mean = 3.68). Interviewees likewise recommended alternative evaluations---such as viva examinations, concept-focused written tests, and ongoing progress monitoring---over grading final outputs alone.

Interviewees reinforced why assessment design shapes learning behavior. Output-only grading actively penalized authentic struggle when incomplete self-built work received worse marks than polished AI-generated submissions:

\begin{quote}
``In my first project I did all of the work alone, learning the required basics by myself. I wanted to do it from scratch to learn. Unfortunately, I couldn't complete the project, but I completed almost 90\%. During the presentation, the instructor stopped me and asked whether I completed the project or not. He gave me the lowest grade and didn't even consider what I learned. On the other hand, those who did the whole project with AI without any learning got 100\%. So this semester I will do the same to save my grade.'' (S7)
\end{quote}

S10 echoed this structural incentive problem and proposed phased evaluation alongside oral defense:

\begin{quote}
``Instead of evaluating projects only on the final submission, dividing them into stages and asking students about their learning, struggles, and confusions---paired with presentations, open discussions, or a viva---would reduce direct copy-pasting and make learning much more effective.''
\end{quote}

Students similarly emphasized continuous instructor engagement: S9 noted that feedback typically occurs only at final submission, whereas milestone check-ins throughout a project would encourage early effort and meaningful reflection. Overall, students did not locate the core challenge in GenAI itself, but in the gap between ubiquitous AI availability and output-driven, policy-ambiguous educational environments.

\section{Discussion}
\label{sec:discussion}

The findings of this study resist simple narratives of either beneficial GenAI adoption or uniform cognitive decline. Instead, they show a socio-technical reality in which learning outcomes are shaped jointly by when students turn to AI, how deadlines affect self-regulation, how grading rewards final output over process, and what teaching resources are available locally.

\subsection{Help-Seeking Timing, Situational Shifts, and the Verification Paradox}
\label{sec:disc_timing}

Prior computing and higher-education studies establish that students use GenAI in very different ways---from seeking conceptual explanations and debugging help to retrieving full solutions---and that passive reliance weakens deeper learning~\citep{3,14,15,17,19,52,64,71}. Help-seeking research similarly notes that students increasingly prefer conversational AI because it feels faster and less socially intimidating than asking peers or instructors~\citep{13,22}. However, much of this work focuses on how often students use AI overall rather than \emph{when} in the problem-solving process they turn to it.

Drawing on the cognitive offloading framework of \citet{risko2016cognitive} and computing help-seeking research~\citep{13,14,22,71}, this study separates \emph{usage frequency} from \emph{help-seeking timing}. As \citet{risko2016cognitive} explain, people offload mental work to external tools based on judgments about task difficulty and tool reliability. In our study, simply using GenAI frequently each week did not explain lower confidence or perceived skill loss. What consistently mattered was whether students tried to solve problems on their own before opening AI. The pedagogical risk, then, lies less in AI use per se than in its premature use---bypassing the initial planning, code tracing, and debugging struggles that build lasting programming ability~\citep{11,20,21,71}. Even then, mental effort does not disappear; it shifts from writing and troubleshooting solutions toward reading, selecting, and adjusting generated outputs. That shift leaves students with a surface familiarity that fades quickly once the chat window is closed.

Our findings also refine user-type models such as the constructive--overreliant--irresponsible categories proposed by \citet{69}, as well as trait-based accounts of AI dependency~\citep{66,70}. Most students did not fit a single fixed profile. Instead, they moved back and forth between constructive use during calmer weeks and shortcut copying when quizzes, labs, and project deadlines piled up. Over-reliance is therefore better understood as a response to specific pressures than a fixed personal habit---meaning that changing course conditions is likely more effective than targeting individual students~\citep{3,33,40}. Seeing over-reliance this way also resolves an apparent contradiction in our data: more than half of students still persisted on their own for a period before seeking help, even though fewer than half felt confident without AI. Independent ability is not permanently lost; it is pushed aside under tight deadlines. Meanwhile, roughly a quarter of students reported that their skills had not weakened---often because they built a strong coding foundation with peers before adopting AI selectively---showing that dependency is neither universal nor inevitable~\citep{8,14}.

Third, our study points to a \emph{Verification Paradox} that challenges optimistic self-reports of AI literacy. Prior experimental research shows that users often trust and accept plausible AI outputs despite warnings~\citep{63}, and programming studies find that novices struggle to spot subtle flaws in generated code~\citep{11}. Consistent with this, most students in our survey said they carefully review and cross-check AI-generated code, yet in practice those reported habits did not lower minimal-change copying. Under deadline pressure, students checked outputs only when something looked suspicious and skipped verification whenever the code appeared to work right away. In everyday coursework, weak oversight therefore stems less from a lack of technical awareness than from rushed habits under time pressure.

\subsection{Social Displacement, Policy Ambiguity, and Grading Incentives}
\label{sec:disc_social}

Within CSCW and HCI, conversational AI is often modeled as a partner that supplements human interaction~\citep{55,56,57}, whereas collaborative learning research shows that peer discussion, mentoring, and teacher feedback involve questioning, disagreement, and shared problem-solving that one-way AI answers rarely replace~\citep{58}. Extending earlier reports of declining peer interaction around GenAI~\citep{3,41,50}, our study shows AI becoming the default first option rather than a backup: around one in five students turned to GenAI first when starting an assignment---far more often than they approached classmates or teaching assistants---and more than three-quarters valued being able to work without waiting on others. Although working alone lowers social barriers to self-directed learning, it comes with a quieter cost: fewer peer study groups, weaker senior--junior mentoring, less student--teacher exchange, and lower attention in class when students assume AI can reconstruct missed lectures later~\citep{35,36}.

Crucially, these shifts do not happen in an institutional vacuum. Building on educator-focused studies of unclear GenAI policies and vulnerable assessments~\citep{24,35,36,40,49,68}, our findings show how policy ambiguity and output-only grading work together to encourage AI shortcuts. Only a quarter of students felt their courses had clear rules on acceptable AI use, leaving many unsure where honest help ends and misconduct begins. The S7 account captures the underlying trap: when a polished final submission earns full marks regardless of how it was produced, while honest, unfinished struggle receives low grades, using AI shortcuts becomes a rational way to protect grades rather than a simple moral lapse. Notably, students did not reject accountability; roughly two-thirds supported process-oriented grading and milestone feedback~\citep{12,60}. This reframes over-reliance as institutionally induced rather than purely individually chosen---and explains why punitive policies alone fail when grading structures continue to reward final output over genuine effort.

\subsection{Designing Learning-Oriented Human--AI Interaction and Assessment}
\label{sec:disc_framework}

Existing HCI responses have focused largely on building specialized AI interfaces---such as CodeAid withholding full code in favor of hints and pseudocode~\citep{9}, PAIGE encouraging reflection through personalized audio~\citep{10}, dialogic chatbots prompting multi-perspective reasoning~\citep{61}, or adaptive explanation tools~\citep{59}. While promising in well-resourced institutions, custom LLM systems often require paid APIs and ongoing technical maintenance that are difficult to sustain in many Global South universities~\citep{28,30}.

\begin{figure}[htbp]
    \centering
    \includegraphics[width=\linewidth]{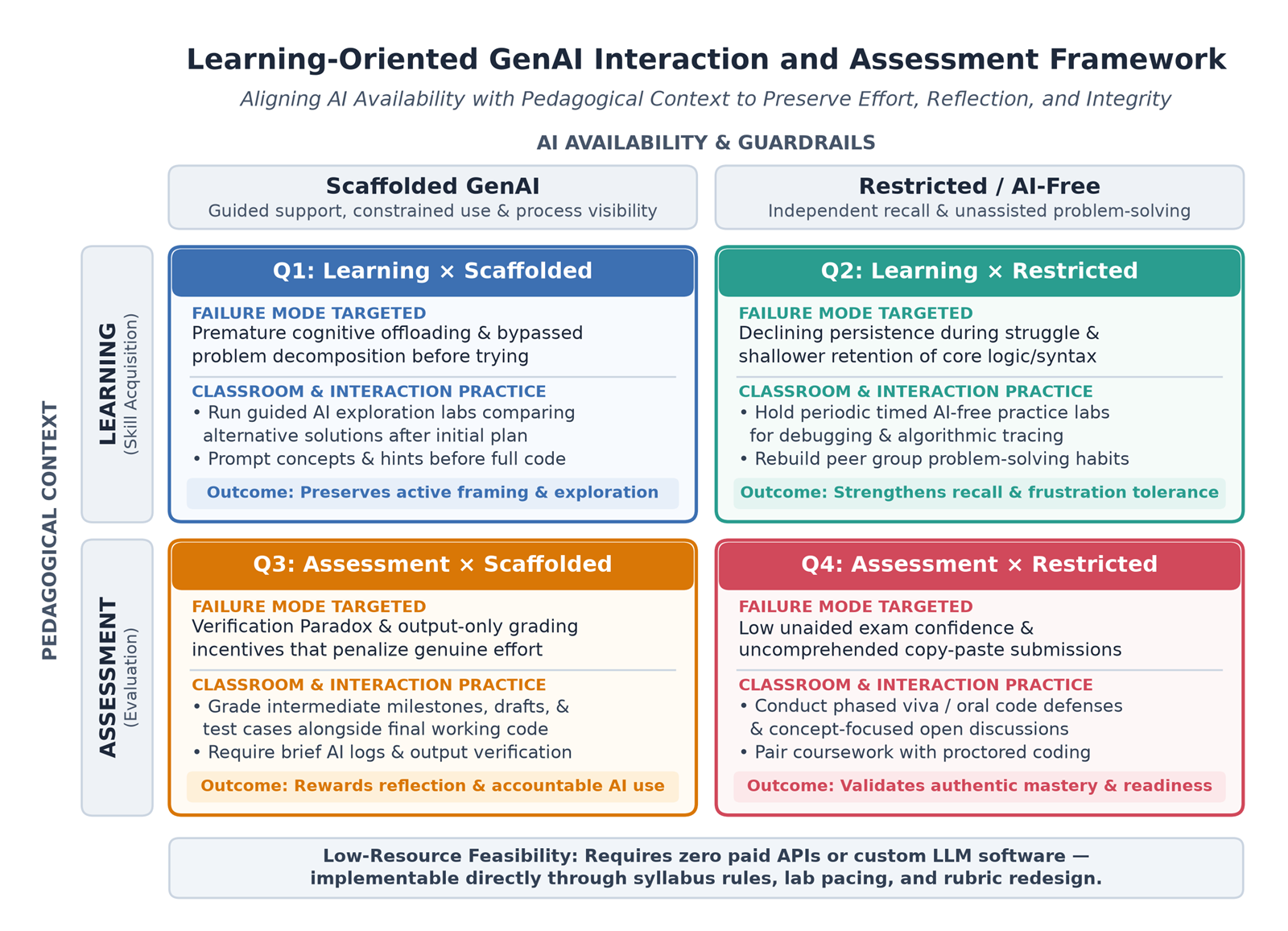}
    \caption{Conceptual two-by-two learning-oriented GenAI interaction and assessment framework aligning AI availability with pedagogical context.}
    \label{fig:interaction_framework}
\end{figure}

Drawing directly on students' preferred course designs (Section~\ref{sec:findings_governance}), we propose a low-cost pedagogical alternative organized along two axes---\textbf{Context} (Learning vs.\ Assessment) and \textbf{AI Availability} (Scaffolded vs.\ Restricted)---as shown in Figure~\ref{fig:interaction_framework}. Rather than relying on blanket bans or bespoke software, each quadrant addresses a specific breakdown observed in our study.

In learning contexts, \emph{Scaffolded GenAI} (Q1) keeps students engaged by asking for an initial attempt and guiding them with hints rather than instant full solutions~\citep{9,10,61,69}, while periodic \emph{Restricted} sessions (Q2) preserve unassisted debugging, code tracing, and peer problem solving so foundational recall and persistence do not fade~\citep{11,20,71}. In assessment contexts, \emph{Scaffolded} evaluation (Q3) grades intermediate drafts, test cases, and brief AI verification logs so unexamined copying no longer pays off~\citep{36,40,49}, while \emph{Restricted} oral code defenses and proctored coding exams (Q4) verify genuine mastery and rebuild confidence without AI~\citep{11,12,71}. Because the framework's core logic is pedagogical rather than technical, it can be adopted without expensive infrastructure~\citep{28,30}. At its heart, learning-oriented GenAI is an interaction design problem: courses must define clearly what thinking the learner should do at each stage and structure AI use to support rather than replace that work~\citep{3,60,64}.

\subsection{Implications for Global South Computing Education}
\label{sec:disc_globalsouth}

Across 11 public and private Bangladeshi universities, this study connects structural resource constraints to students' everyday GenAI practices. Prior comparative work by \citet{28} documented clear disparities between U.S. and Bangladeshi CS students in AI access, affordability, and guidance, while regional studies from COVID-19 and higher education show that large classes, uneven resources, and limited teaching capacity strongly shape how new technologies play out through local policy choices~\citep{23,30,31,32,43,44,45,47}.

Building on \citet{28}, our findings show how GenAI plays two competing roles in a Bangladeshi CS context: it compensates for missing institutional support while also deepening skill dependency. When textbooks are scarce and timely instructor feedback is hard to reach, more than three-quarters of students rely on AI to clarify concepts and keep moving during independent study. Because AI fills real structural gaps rather than serving merely as a convenience, strict bans risk widening educational inequality without addressing faculty or resource shortages~\citep{34,47}.

Yet left unguided under vague rules and output-only grading, that same compensatory tool erodes independent coding confidence and weakens peer learning cultures. Sustainable reform in Bangladesh and similar resource-constrained settings therefore requires coordinated, low-infrastructure steps: clear, example-rich syllabus policies~\citep{34,49}, stronger faculty preparedness and feedback practices~\citep{24,67}, and process-oriented assessment (Figure~\ref{fig:interaction_framework}) that keeps GenAI's accessibility benefits while protecting independent algorithmic reasoning~\citep{17,51}.

\section{Limitations and Future Work}
\label{sec:limitations}

Several limitations shape how these findings should be interpreted. First, this study relies on self-reported survey and interview data collected at one point in time, without course grades or objective coding and critical-thinking tests. As a result, reported skill changes may reflect memory or reporting bias rather than measured learning gains. Second, our convenience and snowball sample ($N = 80$ survey; $N = 10$ interviews) comes mostly from private universities (76.2\% survey; 60.0\% interviews) and mid-to-upper-year students (only 3.8\% first-year), which limits how well the findings apply to public institutions or beginners. The survey also lacks gender and socioeconomic data for subgroup comparisons.

Third, our statistical tests show associations rather than cause and effect, and filling in a small share of missing survey answers ($<$3\%) with item averages may slightly narrow variation. Our data also reflect student views only, leaving out instructors' constraints, grading realities, and long-term outcomes after graduation.

Future work should combine student and instructor perspectives in multi-term classroom studies that pair AI usage logs with objective coding and critical-thinking assessments. Classroom trials across both public and private universities are also needed to evaluate our 2$\times$2 framework and examine how gender, internet access, affordability, and device availability shape GenAI outcomes.

\section{Conclusion}

This study examined how undergraduate computing students in Bangladesh integrate GenAI into their academic practices, highlighting the role of help-seeking timing, academic pressure, and institutional conditions. The findings suggest that the implications of GenAI use depend not simply on usage frequency, but on when students seek assistance and whether they engage in independent problem-solving beforehand. Students described shifting between learning-oriented use and shortcut-oriented practices under concentrated academic deadlines. They also reported changes in peer learning and mentoring, while unclear AI policies and output-focused assessment emerged as important institutional factors shaping these practices.

These findings highlight the need to approach GenAI integration as a pedagogical and socio-technical challenge rather than solely an issue of individual student behavior or tool design. In response, we propose a conceptual, low-infrastructure framework that aligns AI availability with learning and assessment contexts, emphasizing scaffolded assistance, opportunities for unassisted practice, and process-oriented evaluation. Although the framework requires further empirical evaluation, it offers a practical starting point for computing educators seeking to balance the accessibility of GenAI with independent reasoning and collaborative learning. More broadly, this study underscores the importance of context-sensitive approaches to GenAI integration in resource-constrained educational settings.
\bibliographystyle{plainnat}
\bibliography{references}

\end{document}